\documentclass[journal]{IEEEtran}
\usepackage{cite}
\usepackage{amsmath,amssymb,amsfonts}
\usepackage{amsthm}
\usepackage{graphicx}
\usepackage{booktabs}
\usepackage{array}
\usepackage[hidelinks]{hyperref}

\newtheorem{theorem}{Theorem}
\newtheorem{lemma}{Lemma}
\newtheorem{proposition}{Proposition}
\theoremstyle{definition}
\newtheorem{definition}{Definition}

\newcommand{\tr}{^{\top}}

\newcommand{\Rh}{\hat R}
\newcommand{\cA}{\mathcal{A}}
\newcommand{\cU}{\mathcal{U}}
\newcommand{\cW}{\mathcal{W}}

\begin{document}

\title{Certified AC N-1-1 Contingency Screening Using Guaranteed Bounds on the Error of the Linear Prediction}

\author{Timothy~N.~Thacker%
\thanks{T.~N.~Thacker is with the Min H. Kao Department of Electrical Engineering and Computer Science, The University of Tennessee, Knoxville, TN 37996 USA, and with CURENT (e-mail: tthacke3@vols.utk.edu).}}

\markboth{}{Thacker: Guaranteed Error Bounds for AC N-1-1 Contingency Screening}

\maketitle

\begin{abstract}
Planning studies under NERC TPL-001-5.1 category P6 solve an AC power flow for every pair of outages, or screen pairs with linear models whose error in AC is unknown. This paper bounds that error. For each pair, an algorithm computes the linear prediction of the post-outage state, verifies the AC solution exists and is unique within a box around the prediction, rounding errors included. The box bounds every load-bus voltage and every branch loading, and a pair is excluded when all lie within limits. In polar edge coordinates, the bound is assembled from per-element tables without factoring the pair. The same intervals order a search for the worst pair of every violated criterion. On eleven public networks of up to 2,869 buses, all 10,798 Newton solutions evaluated lie inside their intervals. With voltage and thermal criteria, screening plus Newton on the rest is 1.06 to 4.5 times faster than brute force on networks of up to 300 buses. For 89\% of first outages on IEEE 118 and 82\% on ACTIVSg200, the method proves whether one redispatch keeps every second outage within limits. The DC model reports a feasible redispatch for 28 and 11 first outages that have none.
\end{abstract}


\section{Introduction}

\IEEEPARstart{N}{ERC} TPL-001-5.1 category P6 asks whether the system meets its performance requirements after one outage, operator adjustment, and a second outage \cite{nerc_tpl001}. With $n_e$ contingency elements there are roughly $n_e^2/2$ pairs, each requiring an AC power flow, so planners must screen them. Classical selection ranks contingencies using a performance index \cite{ejebe1979,mikolinnas1981,stott1987}, whereas multiple-element screening relies on sensitivities to eliminate pairs \cite{davis2011}. Turitsyn and Kaplunovich filter N-2 line or generator pairs in the DC model without omitting any violating pair \cite{turitsyn2012,kaplunovich2013,kaplunovich2016}, while previous work \cite{thacker2026} derived bounding sets of N-1-1 pairs for linear thermal and voltage models. None of these results applies to the AC equations: a linear model may deem a pair safe that violates an AC limit, and the gap between the two models is not bounded.

This manuscript bounds that error. For every pair, a procedure calculates the linear forecast of the post-outage condition and an interval around it, and checks a condition under which the AC solution exists, is unique in an explicit box, and resides inside that interval. Every floating-point step of this check is bounded. Every branch loading is bounded by the same box. A pair is discarded only if all load-bus voltage intervals fall within bus limits and every loading bound stays below the branch's rating. The remaining pairs are resolved using Newton's method \cite{stott1974,deuflhard2004}, as brute force would resolve them. The study's result is thus the brute-force answer; the screen changes only the run time.

The work asks whether this bound is affordable for every pair, whether it is tight enough to find the worst pairs in AC with generator reactive limits, and whether screening plus Newton on the remainder beats Newton on every pair. The last question required separating the bound's precision from its cost (Section~\ref{sec:trade}). P6 also permits an operator adjustment between the outages. Previous work \cite{thackerLX} solved that problem in DC; here it is treated in AC (Section~\ref{sec:acadj}).

\subsection{Contributions}
\begin{enumerate}
\item A pair equation in polar edge coordinates, extended with branch magnitude differences, in which every outage is a low-rank change of the Jacobian and the second-order remainder depends only on branch-local coordinates (Section~\ref{sec:model}).
\item A bound on the error of the linear prediction of a pair that preserves the signed cancellation between the base sensitivity and the outage correction, requires no factorization of the pair, and remains valid under floating-point arithmetic (Section~\ref{sec:test}).
\item A guaranteed bound on every branch loading from the same box, so that one test screens voltage and thermal criteria (Section~\ref{sec:loading}).
\item A condition under which a pair bounded with fixed bus types also solves the model with generator reactive limits (Section~\ref{sec:test}).
\item A chord test with a free reference point, which verifies the AC solution of pairs far from the base point, mostly without factoring the pair (Section~\ref{sec:tiers}).
\item A best-first search for the worst pair of every violated voltage and thermal criterion, for branch outages, breaker-to-breaker sections and events from a node-breaker layout (Section~\ref{sec:search}).
\item A decision procedure for AC N-1-1 with real-power redispatch, with guaranteed bounds behind both the secure and the insecure outcome (Section~\ref{sec:acadj}).
\item A separation of the accuracy of the bound from its speed, and a rule that picks the setting by total run time (Section~\ref{sec:trade}).
\end{enumerate}

\section{Related Work}\label{sec:related}

\emph{Contingency screening.} Ranking by performance index \cite{ejebe1979,mikolinnas1981} and sensitivity-based filters \cite{stott1987,davis2011} built on distribution factors \cite{guler2007} are fast but give no guarantee, and the ranking may misorder contingencies. The filters of \cite{turitsyn2012,kaplunovich2013,kaplunovich2016,thacker2026} are guaranteed only within a DC or linear model.

\emph{Existence of power flow solutions.} Fixed-point methods give explicit criteria for a power flow solution to exist near a nominal state \cite{bolognani2016,wang2018}, while solvability regions can be constructed around a known solution \cite{dvijotham2018}. Convex relaxations bound the error of the DC approximation \cite{dvijotham2016}. These cover one operating point or one family of injections, and are not organized around the low-rank structure of outages.

\emph{Relaxations and AC feasibility.} Second-order cone and chordal semidefinite relaxations of the power flow equations \cite{jabr2006,molzahn2013} offer lower bounds and can show infeasibility, and deciding AC feasibility is NP-hard \cite{lehmann2016,bienstock2019}. Safe bounds derived from approximate duals \cite{neumaier2004} make such a result rigorous in floating point.

\emph{Verified computation.} Within a box, Interval Newton and Krawczyk operators prove that a zero exists and is unique \cite{krawczyk1969,moore2009,rump2010}; these tools have also been applied to power flow with uncertain data \cite{pereira2012}. The proposed algorithm is a verified computation tailored to one structure: a base Jacobian factored once, outages as low-rank modifications of it \cite{hager1989}, and a remainder local to each branch.

\section{The Pair Equation in Polar Edge Coordinates}\label{sec:model}

Let $x=(\theta,v)$ collect the voltage angles of the non-slack buses and the voltage magnitudes of the PQ buses, and let $f(x)=0$ be the power balance at the base operating point $x_b$, with Jacobian $J$. For a branch $b$ from bus $f$ to bus $t$ with admittance stamp $[[a,b],[c,d]]$, the complex powers depend only on the branch's own quantities: with $\vartheta=\theta_f-\theta_t$,
\begin{equation}
S_f=v_f^2\bar a+v_fv_t\,\bar b\,e^{\mathrm j\vartheta},\qquad S_t=v_t^2\bar d+v_tv_f\,\bar c\,e^{-\mathrm j\vartheta}.
\end{equation}
Gather the branch angle differences, the bus magnitudes and the branch magnitude differences $d_b=v_f-v_t$ into the \emph{edge coordinates} $y=E\,\delta$ of a state change $\delta=x-x_b$; here, $E$ denotes a sparse incidence-type matrix. Each nonlinear term of $f$ then depends on only a few entries of $y$.

\emph{Why edge coordinates.} A remote outage causes entire areas to rotate relative to the slack bus. In rectangular or bus coordinates every bus within the area shifts, and a bus-wise remainder bound is too wide to be of use. In edge coordinates a rigid rotation changes no branch angle difference and costs nothing. The magnitude differences serve a second purpose: the reactive losses of a line scale like $|b|(v_f-v_t)^2$, and a bound written in $(v_f,v_t)$ loses this cancellation when both magnitudes move together. Writing $S_f=A(\vartheta)v_f^2+B(\vartheta)v_fd$ with $A=\bar a+\bar be^{\mathrm j\vartheta}$ small keeps it. Both forms describe the same branch and bound the same remainder, so the algorithm may use, branch by branch, the smaller of the two.

\begin{figure}[t]
\centering
\includegraphics[width=\columnwidth]{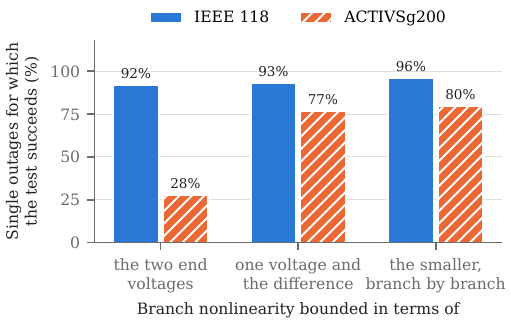}
\caption{Single outages for which the test of Lemma~\ref{lem:super} succeeds at load 1.0, for three ways of bounding the nonlinearity of a branch: with its two end voltages, with one end voltage and the difference of the two, and with the smaller of these bounds for each branch.}
\label{fig:forms}
\end{figure}

Fig.~\ref{fig:forms} compares three ways of bounding the remainder. Each bar is the share of single outages for which the test of Section~\ref{sec:test} passes, so that the AC solution is shown to exist in a box around the linear prediction. The left bars bound branch nonlinearity with both end voltages, the middle bars with one end voltage plus the difference, and the right bars with the tighter bound for each branch. The choice hardly matters on IEEE 118. On ACTIVSg200, where reactive equations carry most of the remainder, the share rises from 28\% to 80\%.

\emph{Outages.} Removing branch $o$ changes the Jacobian by a term of rank at most 4, $J_o=J-U_o\Sigma_oV_o\tr$, and releases a power mismatch $q_o$. For a pair $p=(k,j)$, with $X=[J^{-1}U_k,\,J^{-1}U_j]$, $W=[V_k\tr J^{-1};V_j\tr J^{-1}]$ and the $8\times8$ matrix $K_p$ of the two outages,
\begin{equation}
J_p^{-1}=J^{-1}+X K_p^{-1}W \label{eq:woodbury}
\end{equation}
by the Woodbury identity \cite{hager1989}. The two-sided diagonal scaling $N=D^LK_pD^R$ of Theorem~\ref{thm:twosided}, extending that of \cite{thacker2026}, normalizes the pair matrix. With $y^L_p=EJ_p^{-1}q_p$ the linear prediction, Taylor's theorem with the integral remainder gives the exact pair equation
\begin{equation}
y=y^L_p+EJ_p^{-1}R(y), \label{eq:pair}
\end{equation}
where $R$ gathers the second-order remainders of the branches still in service and of the shunts. Within a box $|y|\le t\le B$, interval bounds on every branch's Hessian give a majorant $|R(y)|\le\Rh_B(t)$, which is quadratic in $t$ with nonnegative coefficients and local to each branch. Because bus voltage magnitudes serve as coordinates, the voltage error of the linear prediction is read directly from $y$.

\section{The Screening Test}\label{sec:test}

\subsection{The Box Test}

\begin{lemma}\label{lem:super}
Let $a\ge|y^L_p|$ and $G\ge|EJ_p^{-1}|$ entrywise, and let $\Rh_B$ be valid on the box $B$. If some $t\le B$ satisfies
\begin{equation}
a+G\,\Rh_B(t)<t \label{eq:strict}
\end{equation}
in every component, then \eqref{eq:pair} has a solution with $|y|\le t$, it is the only solution in that box, and $|y-y^L_p|\le G\,\Rh_B(t)$.
\end{lemma}

\begin{proof}
The map $\phi(s)=a+G\Rh_B(s)$ is monotone, so Picard iteration from $s=0$ increases and stays below $t$; its limit $t_*$ is the minimal fixed point. Because $\phi'$ is monotone and $t-t_*>0$, $GN(t_*)(t-t_*)\le\phi(t)-\phi(t_*)<t-t_*$, where $N$ bounds the derivative of $R$; the Collatz--Wielandt bound \cite{hornjohnson2013} gives a spectral radius below one. The map $y\mapsto y^L_p+EJ_p^{-1}R(y)$ is then a contraction of the box in a weighted max-norm on the range of $E$, which it leaves invariant, and Banach's theorem applies. The bound follows from $|y-y^L_p|\le G\Rh_B(|y|)\le G\Rh_B(t)$.
\end{proof}

\begin{figure}[t]
\centering
\includegraphics[width=\columnwidth]{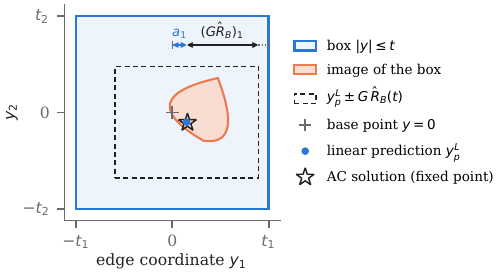}
\caption{Lemma~\ref{lem:super} in two edge coordinates (illustrative quadratic remainder). The map of \eqref{eq:pair} sends the box $|y|\le t$ into the dashed box $y^L_p\pm G\Rh_B(t)$, which lies in $|y|\le t$ because $a+G\Rh_B(t)<t$ (top, for $y_1$); its fixed point is the AC solution.}
\label{fig:boxmap}
\end{figure}

The Lemma asserts that the map on the right of \eqref{eq:pair} sends the box $|y|\le t$ into itself (Fig.~\ref{fig:boxmap}). Brouwer's theorem then gives a fixed point inside this box, an AC solution; because the inequality is strict, the map is a contraction, so the solution is unique there. Each image, the fixed point included, lies within $G\Rh_B(t)$ of the linear prediction, which is the error bound.

\begin{figure}[t]
\centering
\includegraphics[width=\columnwidth]{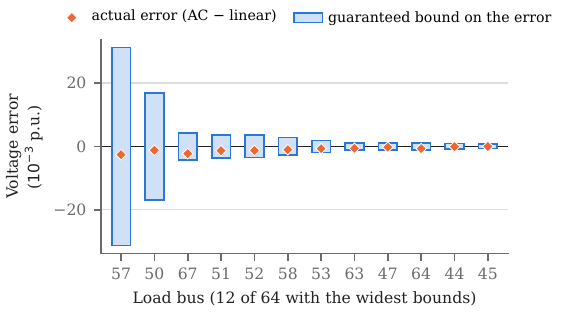}
\caption{Error of the linear prediction of the load-bus voltages for the outage of lines 56--57 and 64--65 of IEEE 118, at the 12 of 64 load buses with the widest bounds: the guaranteed bound $\pm(G\Rh_B(t))_i$ and the actual error, from the AC power flow.}
\label{fig:errorbars}
\end{figure}

A pair is \emph{bounded} when \eqref{eq:strict} holds. Its AC voltage at PQ bus $i$ then lies in the interval
\begin{equation}
v_i+(y^L_p)_i\pm\bigl(G\,\Rh_B(t)\bigr)_i, \label{eq:interval}
\end{equation}
which is the linear prediction with a guaranteed error margin. Section~\ref{sec:loading} converts that same box into a bound on each branch loading; the pair is \emph{screened out} when every PQ-bus interval stays within its voltage limits and every loading bound within its branch rating. Fig.~\ref{fig:errorbars} shows the bound for one pair of IEEE 118, the outage of lines 56--57 and 64--65. Among the 12,897 pairs whose voltage intervals fall inside limits on IEEE 118, it is the one with the widest interval, $\pm0.031$~p.u.\ at bus 57. The true error, from the AC solution, is at most 0.0026~p.u.\ and remains within the bound at every bus.

The lemma needs only some $t$ fulfilling \eqref{eq:strict}. The method searches for one by Picard iteration from a warm start. A Picard limit is a fixed point and does not satisfy \eqref{eq:strict} strictly, so the method then inflates the last iterate slightly along an approximate Perron vector of the derivative. The result relies solely on the final strict check.

\subsection{Bounding the Pair's Sensitivity and Linear Step}

The pair's matrix $EJ_p^{-1}$ is never factored. Write $M_0=EJ^{-1}$, $F^s=EXD^R$ and $W^s=D^LW$ as computed, let $N_c^{-1}$ be the computed inverse of the $8\times8$ matrix $N$, and let $G_0$, $\bar F$, $\bar W$ and $N_b$ be entrywise bounds on the exact $|EJ^{-1}|$, $|EXD^R|$, $|D^LW|$ and $|N^{-1}|$ whose excess over the computed values bounds the error of those values (Section~\ref{sec:rounding}): $|EJ^{-1}-M_0|\le G_0-|M_0|$, and likewise for $F^s$, $W^s$ and $N_c^{-1}$.

\begin{proposition}\label{prop:dense}
With $P=M_0+F^sN_c^{-1}W^s$,
\begin{align}
|EJ_p^{-1}|\le{}&|P|+\gamma\,(|M_0|+|F^s||N_c^{-1}||W^s|)+(G_0-|M_0|)\nonumber\\
&+(\bar F-|F^s|)N_b\bar W+|F^s|(N_b-|N_c^{-1}|)\bar W\nonumber\\
&+|F^s||N_c^{-1}|(\bar W-|W^s|), \label{eq:gbound}
\end{align}
where $P$ on the right is the computed matrix and $\gamma$ is the rounding constant of forming it. The factored bound $|EJ_p^{-1}|\le G_0+\bar FN_b\bar W$ also holds, and the test uses the entrywise minimum of the two.
\end{proposition}

\begin{proof}
By \eqref{eq:woodbury}, $EJ_p^{-1}=M_0+(EXD^R)N^{-1}(D^LW)$ in exact arithmetic. Expand $XYZ-xyz=(X-x)YZ+x(Y-y)Z+xy(Z-z)$ with each computed factor $x$ and its exact counterpart $X$, and take absolute values term by term. The second term of \eqref{eq:gbound} covers the rounding of $P$.
\end{proof}

The first term keeps the signed cancellation between base sensitivity and outage correction, which bounds built from absolute values of the factors lose. At nominal load on IEEE 39, the bound from factors bounds 13.9\% of pairs, this one 30.2\%, and the exact $|EJ_p^{-1}|$ from the pair's own factored Jacobian, the ceiling for tests of this family, 40.7\%. The linear step $y^L_p=EJ_p^{-1}(q_k+q_j)$ is bounded the same way. Given $M_0q_p=M_0q_k+M_0q_j$, its dense products come from per-element tables.

\subsection{Floating-Point Rounding}\label{sec:rounding}

The bound applies to the exact model given by the stored double-precision data. Three results make every computed quantity a bound on its exact counterpart \cite{higham2002,rump2010}.

\begin{lemma}\label{lem:r1}
If $\|I-ZA\|_\infty\le\varepsilon<1$, then $A$ is nonsingular and $|A^{-1}-Z|\le\frac{\varepsilon}{1-\varepsilon}\mathbf 1\hat z\tr$ entrywise, with $\hat z_j=\max_i|Z_{ij}|$.
\end{lemma}
This is the Neumann series of $(ZA)^{-1}$ \cite{higham2002,rump2010}.

\begin{lemma}\label{lem:r2}
For $A'=A-USV\tr$ and $Z'=Z+XPW$ with any $P$ and computed $X=ZU+dX$ and $W=V\tr Z+dW$,
\begin{multline*}
I-Z'A'=(I+XPV\tr)(F-dX\,SV\tr)\\+XRV\tr-XP\,dW\,A',
\end{multline*}
where $F=I-ZA$ and $R=S-P(I-V\tr XS)$.
\end{lemma}
\begin{proof}
From $ZA=I-F$ and $ZU=X-dX$, $I-ZA'=F-dX\,SV\tr+XSV\tr$. From $WA'=V\tr ZA'+dW\,A'$, $I-Z'A'=(I+XPV\tr)(I-ZA')-XPV\tr-XP\,dW\,A'$. Inserting the first leaves, besides the terms in $F$, $dX$ and $dW$, $(I+XPV\tr)XSV\tr-XPV\tr=XRV\tr$.
\end{proof}

Lemma~\ref{lem:r2} carries the defect of the base inverse through any low-rank modification with a few matrix--vector products, so the defect of a pair never needs an $O(n^3)$ residual. All remaining operations are sums of nonnegative terms, bounded by $\gamma_k=ku/(1-ku)$ and rounded upward.

\begin{theorem}\label{thm:rigor}
Lemma~\ref{lem:super} with $G$ and $a$ from Proposition~\ref{prop:dense}, each table enlarged by Lemma~\ref{lem:r1} and Lemma~\ref{lem:r2}, the left side of \eqref{eq:strict} rounded up, and trigonometric bounds rounded outward, holds for the exact model, provided no operation underflows or overflows.
\end{theorem}
\begin{proof}
It suffices that $J_p$ is nonsingular and that every computed quantity in \eqref{eq:strict} bounds its exact counterpart. (i) The residual of the computed $J^{-1}$ plus its rounding and that of the entries of $J$ bounds the defect, and Lemma~\ref{lem:r1} gives $G_0$, $\bar F$ and $\bar W$. For the stored inverses of single outages, Lemma~\ref{lem:r2} first bounds the defect, plus the rounding of forming them. (ii) The same enclosure bounds $N$. If $\rho\ge\|I-N_c^{-1}N\|$ and $\rho<1$, as the test requires, $N$ is nonsingular and $\|N^{-1}-N_c^{-1}\|\le\|N_c^{-1}\|\rho/(1-\rho)$, which gives $N_b$. Then $K_p$ is nonsingular, and so is $J_p$ by the matrix determinant lemma. (iii) Proposition~\ref{prop:dense} gives $G$ and, applied to the released mismatch with its rounding and the residual of the stored base point, $a$. (iv) The second-derivative bounds in $\Rh_B$ are rounded outward. (v) The rest are sums of nonnegative terms, so the left side of \eqref{eq:strict}, rounded up, is at least the exact one.
\end{proof}

\begin{figure}[t]
\centering
\includegraphics[width=\columnwidth]{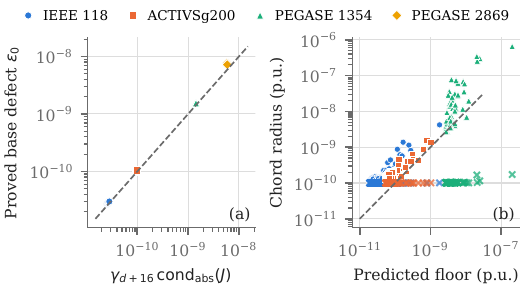}
\caption{(a) Guaranteed base defect against $\gamma_{d+16}\,\mathrm{cond}_{\rm abs}(J)$, every network and loading; the dashed line is equality. (b) Rigorous (filled) and floating-point ($\times$) radii of the tier-1 chord test of Section~\ref{sec:tiers} against their predicted floor: the rigorous radius tracks the floor, and the floating-point radius claims more accuracy than the arithmetic supports.}
\label{fig:margin}
\end{figure}

The required margin is predictable. The guaranteed base defect follows $\varepsilon_0\approx(1.1\text{--}1.3)\,\gamma_{d+16}\,\mathrm{cond}_{\rm abs}(J)$, where $d$ denotes the maximum bus degree and $\mathrm{cond}_{\rm abs}$ is Skeel's condition number \cite{skeel1979} with respect to the Jacobian's absolute terms. From IEEE 118 to PEGASE 2869 it grows 270-fold and moves the screening radius by $3\times10^{-8}$ to $3\times10^{-5}$ relative (Fig.~\ref{fig:margin}). The margin is computed, not assumed, for two reasons. A pair islanding a bus has a singular Jacobian, and a test that ignores rounding screened out such pairs on ACTIVSg200. And a fixed Newton tolerance of $10^{-12}$, below the PEGASE 1354 evaluation floor, keeps a solver tier from starting there.

\subsection{From Voltage to Loading}\label{sec:loading}

The box of Lemma~\ref{lem:super} bounds every edge coordinate, not only the voltage magnitudes. A branch's terminal power depends on four of them: the two end magnitudes, their difference, and the angle difference. Any bounded pair thus has a guaranteed bound on every branch loading, with no further AC computation. Define $\hat v_f$, $\hat v_t$, and $\hat\vartheta$ as the linear prediction values, with radii $r_f$, $r_t$, $r_\vartheta$, and $r_d$ that bound how far $v_f$, $v_t$, $\vartheta$, and $d_b$ lie from $\hat v_f$, $\hat v_t$, $\hat\vartheta$, and $\hat v_f-\hat v_t$. These radii come from \eqref{eq:interval} and the rounding used to form the centers, and are zero for the fixed magnitudes of PV and slack buses.

\begin{proposition}\label{prop:flow}
Let a pair be bounded, $m=\min(r_\vartheta,2)$ and $\hat e=e^{\mathrm j\hat\vartheta}$. Then
\begin{equation}
|S_f|\le(\hat v_f+r_f)\bigl(|\bar a\hat v_f+\bar b\hat v_t\hat e|+\min(D_1,D_2)\bigr), \label{eq:flow}
\end{equation}
with $D_1=|a|r_f+|b|(r_t+\hat v_tm)$ and $D_2=|\bar a+\bar b\hat e|\,r_f+|b|\bigl(m(\hat v_f+r_f)+r_d+|\hat v_f-\hat v_t|m\bigr)$, and likewise for $|S_t|$. Evaluated with the two moduli given an absolute error of $\gamma_8$ times the sum of their absolute terms, cosine and sine within $8u$, and the rest rounded up, the computed bound holds for the exact model.
\end{proposition}
\begin{proof}
$|S_f|=v_f|z|$ with $z=\bar av_f+\bar bv_te^{\mathrm j\vartheta}$, and $|e^{\mathrm j\vartheta}-\hat e|\le m$. Expanding $z$ around $(\hat v_f,\hat v_t,\hat\vartheta)$ term by term gives $D_1$. Writing $v_t=v_f-d_b$, $z=(\bar a+\bar be^{\mathrm j\vartheta})v_f-\bar be^{\mathrm j\vartheta}d_b$, and the same expansion around $(\hat v_f,\hat v_f-\hat v_t,\hat\vartheta)$ gives $D_2$. The two moduli are computed with cancellation and get the absolute term; every other quantity is a sum of products of nonnegative numbers, as in Theorem~\ref{thm:rigor}.
\end{proof}

On a line $\bar a\approx-\bar b$, so $|\bar a+\bar b\hat e|$ remains small: $D_1$ charges each end's movement separately, whereas $D_2$ keeps the cancellation when both ends move jointly and reduces the excess of the bound over the flow fivefold on IEEE 118. A branch in the outage carries no flow. Thus the pair test of this paper is one test for both criteria; the flow bound costs roughly one-tenth of the voltage test (Section~\ref{sec:cases}).

\subsection{Generator Reactive Limits}\label{sec:qlim}

With reactive limits, a PV bus switches to PQ at its violated limit \cite{stott1974}. A pair bounded in the fixed-type model may then not describe the limited model.

\begin{proposition}\label{prop:qcons}
Suppose a pair is bounded with box $t$, and for every PV bus $i$ the interval of its reactive injection over the box, from a second-order expansion of the branch flows with interval Hessians, lies inside $[q^{\min}_i,q^{\max}_i]$, and every bus held at a limit stays on the correct side of its setpoint. Then the fixed-type solution in the box solves the model with limits.
\end{proposition}
\begin{proof}
Let $y$ be the solution in the box. At a PV bus the voltage magnitude is fixed, so $q_i$ is a constant plus the flows of the branches in service at $i$. By Taylor's theorem along the segment from $0$ to $y$, which lies in the box, each flow is its linear part plus a remainder bounded by the interval Hessian, so $q_i$ lies in its interval and within its limits. A bus held at a limit has $q_i$ there and its voltage on the correct side of the setpoint. These are the conditions of the model with limits.
\end{proof}

Bounding $|h_i\tr EJ_p^{-1}|\Rh_B(t)$ per PV bus, rather than $|h_i|$ times the edge remainder, preserves the cancellation among branch flows at a generator bus and tightens intervals by 24\% on IEEE 118. Pairs predicted to switch a known set of generators are screened on a base that holds those generators at their limits.

\section{A Chord Test for Pairs Far From the Base}\label{sec:tiers}

The Section~\ref{sec:test} test works from the base point and fails when a pair moves the state far from it; such pairs are then solved. A solver returns a point where the mismatch is small; an exact solution need not lie nearby. When the chord test described here succeeds, it proves that one does.

\emph{The chord method.} Newton's method factors a fresh Jacobian at each iterate. The chord method, or simplified Newton, factors the Jacobian once, at a reference point $x_r$, and reuses this factorization in every step \cite{ortega1970,kelley1995,deuflhard2004}. In one dimension, every step follows a straight line of that fixed slope, a chord, rather than the tangent at the current iterate. Each step costs less, and a power flow solution is a fixed point of the step.

\emph{The chord test.} Run the chord method to an iterate and draw a small box around it. If one chord step maps the whole box into itself and shrinks distances inside it, exactly one AC solution lies in the box. This is the argument of Lemma~\ref{lem:super} with another map and another center: the box is now around a computed solution, so it is small, about $10^{-10}$~p.u.\ on the small systems. The test only needs the derivative of the step over the box, which is small when $x_r$ is close to the solution.

The test is carried out in current-injection form, with $x$ the real and imaginary parts of the non-slack bus voltages and the reactive outputs of PV buses. The network part is linear; a branch outage removes a term of real rank at most four, while generator outages, load losses, or reactive-limit switching affect only bus-local equations. In real form a pair reads $\Phi_p(x)=\mathbf Y_px-g_p(x)=0$ with $g$ bus-local, and one Newton step from the base gives $\cA_p=\cA-U_p\Sigma_pV_p\tr$ with $\cA=\mathbf Y-g'(x_b)$.

$\cA$ is not symmetric when losses are present, and the symmetric normalization of \cite{thacker2026} yields coupling values exceeding unity for a quarter of the IEEE 118 pairs. The two-sided scaling $N=D^LK_pD^R$ of Section~\ref{sec:model} eliminates the excess.

\begin{theorem}\label{thm:twosided}
Let $K_{oo}=X_o\Lambda_oY_o\tr$ be a singular value decomposition, $D^L_o=X_o\Lambda_o^{-1/2}X_o\tr$ and $D^R_o=Y_o\Lambda_o^{-1/2}Y_o\tr$, so that $D^L_oK_{oo}D^R_o=X_oY_o\tr$ is orthogonal, and let $c=\max(\|G_{kj}\|,\|G_{jk}\|)$ with $G_{kj}=-D^L_kV_k\tr\cA^{-1}U_jD^R_j$. If $c<1$, the pair interaction bounds of \cite{thacker2026} hold with the same constants $c/(1-c)$ and $1/(1-c)$, without symmetry.
\end{theorem}
\begin{proof}
$D^LK_pD^R=\Omega(I+\Omega\tr\tilde G)$ with $\Omega$ block diagonal and orthogonal and $\|\Omega\tr\tilde G\|=c$; the proof of Theorem~5(ii) of \cite{thacker2026} applies.
\end{proof}

With it, the lossy coupling is below one for every IEEE 118 pair (median 0.005, maximum 0.871).

The chord step with matrix $\cA_r=\mathbf Y_p-g'(x_r)$ is $T(x)=x-\cA_r^{-1}\Phi_p(x)$. Because $g$ is bus-local, $T'$ is bounded on a box of group radii $t$ around $x_r$ by $G_rN(t)$, with $G_r$ the block norms of $\cA_r^{-1}$ and $N(t)$ block diagonal.

\begin{theorem}\label{thm:chord}
Let $x^{(m)}$ be an iterate and $s$ the group norms of $\cA_r^{-1}\Phi_p(x^{(m)})$. If $\rho\ge s+G_rN(t)\rho$ with $t=|x^{(m)}-x_r|+\rho$, and the spectral radius of $G_rN(t)$ is below one, the pair's AC equations have exactly one solution in $|x-x^{(m)}|\le\rho$.
\end{theorem}
\begin{proof}
$T$ maps the box into itself, and with $w=(I-G_rN)^{-1}\mathbf 1>0$ it contracts in the max-norm weighted by $w$; Banach's theorem applies.
\end{proof}

The reference point is free, and four choices are tried in order of cost. Tier 1 takes $x_r=x_b$, applied by Woodbury from the base factors with no factorization of the pair. Tier 2 moves $x_r$ to the iterate on a greedy bus set of 8 to 64 buses, a Woodbury update of rank at most three per bus. Tier 3 takes the N-1 solution of the pair's element with the larger single deviation, one factorization per element and a rank-4 term per partner. Tier 4 factors the pair at its own Newton iterate. The test is Krawczyk's existence test \cite{krawczyk1969,rump2010} with the preconditioner $\cA_r^{-1}$ taken at $x_r$ and with norm bounds in place of interval arithmetic; tier 4 is the preconditioner of the standard Krawczyk test. The argument of Theorem~\ref{thm:rigor} covers every tier when the step bound gains $|Z|\Delta\Phi$, with $\Delta\Phi=\gamma_{d+12}(|Y||V|+|S|/|V|)$ the evaluation error of $\Phi$. This term sets a floor on every rigorous radius, $\||Z|\Delta\Phi\|/(1-s)$ for contraction factor $s$, and every solver tolerance used in the tiers must scale with $\max|Y||V|$.

\section{Search for the Worst Pairs}\label{sec:search}

A \emph{criterion} is a bus voltage in one direction, $s\,v_i$ with $s=\pm1$, or the apparent power of a branch. It is violated when its worst value over all pairs exceeds its limit. A \emph{bounding set} is a set of pairs that contains a worst pair for every violated criterion. When several pairs tie, the search selects them so the set is as small as possible \cite{thacker2026}. The set is not claimed to be the minimum for the study; it depends on the assumed limits, and pairs lacking an AC solution are listed alongside it.

Following the best-first strategy of \cite{thacker2026}, each bounded pair is assigned a \emph{key} for every criterion, an upper bound on its value from the interval \eqref{eq:interval}. Keys are extracted in descending order, and Newton's method evaluates a pair only if its key can still exceed both the best value found so far and the limit. A criterion is closed once no unevaluated key can. Pairs lacking an AC solution are reported, and pairs that are not bounded have no key and are always evaluated.

\begin{proposition}\label{prop:search}
Let the value of a pair be the one at the AC solution that brute force returns. If every key is an upper bound on the pair's value, the search returns the violated criteria and the worst values that brute force returns, and a bounding set.
\end{proposition}
\begin{proof}
This is the exactness part of Theorem~3 of \cite{thacker2026}, which uses only that the bounds are valid; pairs without a key are evaluated.
\end{proof}

By Theorem~\ref{thm:rigor}, the keys are upper bounds at the AC solution within the box. While Lemma~\ref{lem:super} does not rule out another solution outside this box, which brute force could in principle return, all 10,798 Newton solutions of Table~\ref{tab:sweep} lie inside their intervals. For thermal criteria, the key is the bound of Proposition~\ref{prop:flow}. With reactive limits, only pairs that satisfy Proposition~\ref{prop:qcons} retain a key.

\emph{Breaker-to-breaker sections and node-breaker events.} A section is the set of branches that a fault isolates between breakers. Two-terminal sections with zero-injection interior buses reduce exactly to one two-port by Kron reduction \cite{dorfler2013}. A section of any rank enters the test as a low-rank outage whose isolated buses have their equations replaced and their load lost. From a synthetic node-breaker layout (rings, breaker-and-a-half, taps), a topology processor produces P1 elements and P6 pairs. Pairs that split a bus or isolate an injection (1--2\% of pairs) have no key and are always evaluated.

\section{AC N-1-1 With Redispatch}\label{sec:acadj}

The search so far holds the dispatch fixed. P6 permits an adjustment $u$ after the first contingency $k$ but before the second, and one $u$ must serve all partners $j$. Here $u$ is the real-power change at the non-slack generators, within the ramp box $\cU_k$; the slack absorbs the balance and the losses. The scenarios are $k$ and every non-islanding $(k,j)$, and the criteria are branch-end ratings and voltage bands, both calibrated on N-1 as in \cite{thacker2026}.

\begin{definition}
First contingency $k$ is \emph{AC-secure} if some $u\in\cU_k$ gives every scenario an AC solution that meets every criterion, and \emph{AC-insecure} otherwise.
\end{definition}

Deciding this includes AC feasibility, which is NP-hard \cite{lehmann2016,bienstock2019}; consequently, no polynomial-cost method can decide every $k$. The procedure assigns one of three outcomes to each $k$, and the first two are guaranteed. Helly's theorem, which bounds witnesses in the linear model, does not apply here: the set of controls at which a scenario is acceptable need not be convex.

\emph{Secure.} If, at a stored $u^*\in\cU_k$, the post-$k$ state and all post-$(k,j)$ states are enclosed by the tests of Sections~\ref{sec:test} and~\ref{sec:tiers}, and the criteria hold over each box (a magnitude moves by at most its radius, and a branch-end power by an explicit bound in the radii and the stamps, including rounding), then $k$ is AC-secure with adjustment $u^*$. The control comes from a trust-region sequential linear program (SLP); should this stall, a minimax search \cite{madsen1975} follows. Both are heuristics whose output the tests verify.

\emph{Insecure.} Lift each scenario to $c_{ii}=|V_i|^2$ and $w_{il}=V_i\overline{V_l}$. Flows, balances, set points and voltage criteria are linear in $(c,w)$; the rotated cone $|w_{il}|^2\le c_{ii}c_{ll}$ \cite{jabr2006} is outer-approximated by the cuts $2n_1\mathrm{Re}\,w_{il}+2n_2\mathrm{Im}\,w_{il}+n_3(c_{ii}-c_{ll})\le c_{ii}+c_{ll}$ for unit $n$, and $|S|\le R$ by $\mathrm{Re}(e^{-\mathrm j\phi}S)\le R$. Two further families are valid at every AC point: current cuts, since $|I_a|^2$ is linear in the lift and bounded by $R^2/\ell_a^2$ when $|V_a|\ge\ell_a$; and clique cuts $v^HM_Kv\ge0$ on the maximal cliques of a chordal extension, which converge to the chordal semidefinite programming (SDP) relaxation \cite{molzahn2013}. They remove the fictitious losses that $2\times2$ cones allow on meshed networks; on IEEE 118, for $k=2$ and partner 9, the cones alone dissipate 5.5~p.u.\ against 1.1~p.u.\ in AC.

\begin{theorem}\label{thm:insecure}
Let $\cW$ be a set of partners and write the cut system of scenarios $\{k\}\cup\cW$, every row softened by one scalar $\omega$, as $Az\le b+\omega\mathbf 1$ with finite bounds $l\le z\le\bar u$. For any $y\ge0$ let $r=A\tr y$ and $\nu(y)=\sum_i\min(r_il_i,r_i\bar u_i)-b\tr y$. If $\nu(y)>0$, $k$ is AC-insecure.
\end{theorem}
\begin{proof}
A secure adjustment would place the lifted acceptable states in the system at $\omega=0$. There $r\tr z\le b\tr y$, while $r\tr z\ge\sum_i\min(r_il_i,r_i\bar u_i)$ on the box.
\end{proof}

This is the safe bound of \cite{neumaier2004} on the phase-1 problem. Any $y$ works, so the solver's duals \cite{huangfu2018} give a valid bound once $\nu(y)$ is evaluated in floating point and reduced by its rounding bound; each cut direction is shrunk by $1-4u$, so the stored row is valid for the stored direction. A conic solver \cite{goulart2024} proposes the cut directions, and a failed conic solve costs strength only. The sets of feasible controls in the relaxation are polyhedra, so Helly's theorem \cite{helly1923} gives an insecurity witness of at most $\dim\cU_k+1$ scenarios, and a deletion filter \cite{chinneck2008} finds an irreducible one.

\emph{Undecided.} The secure test needs a control that works, and the insecure test needs a relaxation that is infeasible. A first contingency is \emph{undecided} when the budget ends with neither: every control the search tried violates some limit, and the relaxation still admits one that does not (or its solution did not finish). It is reported with the best control found, the worst criterion value $\bar\phi>0$ there, the scenario and criterion that bind, and the relaxation bound $\underline\phi$, so that another solver can reproduce the violation. The smallest violation any control can reach lies between $\underline\phi$ and $\bar\phi$. A planner should treat an undecided first contingency as insecure until a control is found.

A secure $k$ also receives a witness, defined by sufficiency: a partner set whose scenarios alone lead the SLP to a control that keeps all scenarios within limits, reduced via a deletion filter. The bounding set with redispatch is the union of $\{k\}\times\cW_k$ over $k$, alongside the undecided first contingencies.

\section{Accuracy and Speed}\label{sec:trade}

The guarantee is identical at any setting; the setting alters only the tightness of the bounds in \eqref{eq:strict}, how hard it seeks a passing $t$, and so how many safe pairs are screened out.

Even the tightest setting leaves some safe pairs: the majorant captures the maximum curvature across the entire box, $G$ adds magnitudes that cancel in the actual response, and a single box must hold in every coordinate at once.

Table~\ref{tab:devices} lists the techniques that make the test faster. Each is a change to the search only (a pair that could pass may fail, and never the reverse), the same quantity evaluated differently, or a new rigorous bound that is cheaper and somewhat looser. Two techniques separate the settings. The \emph{tight} setting keeps the whole matrix $|P|$ of \eqref{eq:gbound} and runs the Picard search to convergence ($10^{-6}$) with 12 power steps and 8 box rounds. The \emph{fast} setting keeps $|P|$ exact only on a $64\times128$ block around the outage when $|P|$ has more than $2\times10^5$ entries, using the triangle inequality elsewhere, and stops the search at a relative step of $3\times10^{-2}$ with 2 power steps and 5 rounds.

\begin{table}[t]
\centering
\caption{Speed Techniques, Their Kind, and What They Cost in Accuracy}
\label{tab:devices}
\footnotesize
\begin{tabular}{@{}p{3.15cm}p{1.15cm}p{2.0cm}c@{}}
\toprule
Technique & Kind & Measured cost & Tight\\
\midrule
Remainder by $3\times3$ blocks; box coefficients batched & same & none ($10^{-15}$) & yes\\
Dense product in float32, inputs rounded up & looser & $\le0.03\%$ & yes\\
Linear step from per-element tables & looser & radii to $10^{-7}$ & yes\\
Single elements through the factored operator, in batches & looser & median $1.001\times$ & yes\\
Pair search started from the two single fixed points & search & none measured & yes\\
Last Picard step as inflation direction & search & none measured & yes\\
Exact cancellation only on a $64\times128$ block & looser & 0.1--2\% of pairs & no\\
Search tolerance $3\times10^{-2}$, 2 power steps, 5 rounds & search & 0--0.1\% of pairs & no\\
\bottomrule
\end{tabular}
\end{table}

\emph{The rule.} The goal is total run time with zero unsafe exclusions; the share of pairs screened out is a means. A technique is kept when the screening time it saves per pair exceeds the Newton time of the pairs it no longer screens out:
\begin{equation}
\Delta t_{\rm screen}>\Delta c\cdot t_{\rm Newton}, \label{eq:rule}
\end{equation}
where $\Delta c$ is the proportion of such pairs. On PEGASE 1354, the $64\times128$ block saves approximately 120\,ms per pair and costs 0.1\% of pairs, roughly 0.03\,ms of Newton time per pair. The fast setting follows from this rule.

\section{Case Studies}\label{sec:cases}

\subsection{Setup}

The networks are public cases from MATPOWER and pandapower \cite{zimmerman2011,thurner2018}: RTS-24, IEEE 30, 39, 57, 118 and 300, PEGASE 89, 1354 and 2869 \cite{fliscounakis2013,josz2016}, and the synthetic ACTIVSg200 and ACTIVSg2000 \cite{birchfield2017}. One rule sets the limits of every element: the lower voltage limit of a PQ bus is the smaller of 0.95~p.u.\ and its base voltage minus 1.25 times its largest N-1 drop, the upper limit is the larger of 1.05~p.u.\ and the same with the largest rise, and drops and rises are not taken smaller than their 25th percentile over the PQ buses. Every converged N-1 state is then within limits; a flat 0.95~p.u.\ would be violated on IEEE 118 before any outage. A branch's rating is 1.25 times its largest MVA flow over the base case and every single outage, or 1.25 times the 25th percentile of these flows over all branches if that is larger. Elements are branches whose outage keeps the network connected; pairs that island a bus are excluded as in \cite{thacker2026}. The fixed-type (PV) model is used except where reactive limits are stated. All times are process CPU time on one core of one desktop, with screening and brute force run in the same process.

\subsection{The Bound on Eleven Networks}

The settings were frozen and run on every network in seven operating conditions: load scaled to 0.8, 1.0, 1.1 and 1.2, voltage setpoints lowered by 0.02 p.u., reactive load raised by half, and a shifted dispatch. In each condition, 150 sampled elements give up to 4,000 pairs (1,000 on ACTIVSg2000), and up to 150 bounded pairs per condition are solved with Newton's method and compared with their intervals. Table~\ref{tab:sweep} gives the results. Across 10,798 checks no bound was violated; the largest ratio of an error to its bound is 0.99.

\begin{figure}[t]
\centering
\includegraphics[width=\columnwidth]{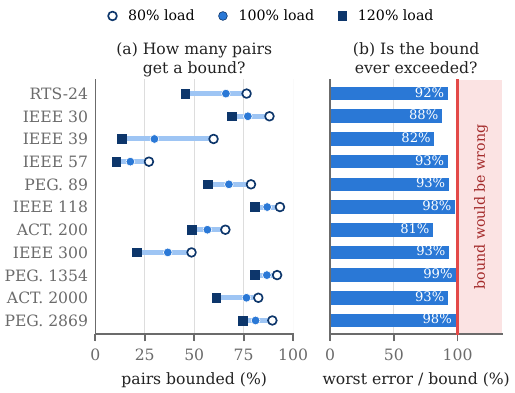}
\caption{The runs of Table~\ref{tab:sweep}. (a) Share of the sampled pairs that are bounded, at three loads. (b) Largest error of the linear prediction found by Newton's method, as a percentage of its guaranteed bound, over all operating conditions. No error exceeds its bound (red line).}
\label{fig:coverage}
\end{figure}

Fig.~\ref{fig:coverage} presents the same runs. Panel (a) is the share of sampled pairs with a guaranteed bound; as load increases, fewer pairs remain bounded, and the three conditions not drawn fall between the 80\% and 120\% loads on every network. Panel (b) checks the bound: Newton's method gives the actual error of the linear prediction at each checked pair, and the bar is the largest ratio of an error to its bound over all conditions. A bar past 100\% would be a wrong bound; none is. Bars near 100\% show that the bound is almost reached in the worst case.

\begin{table}[t]
\centering
\caption{Pairs Bounded and Checks Against Newton's Method (Fast Setting)}
\label{tab:sweep}
\footnotesize
\begin{tabular}{@{}lrrrrr@{}}
\toprule
Network & Branches & Nominal & Range & Checks & Worst\\
\midrule
RTS-24 & 38 & 66.0\% & 46--77\% & 1,050 & 0.92\\
IEEE 30 & 41 & 77.1\% & 69--88\% & 1,050 & 0.88\\
IEEE 39 & 46 & 29.9\% & 14--60\% & 898 & 0.82\\
IEEE 57 & 80 & 17.7\% & 11--27\% & 1,050 & 0.93\\
PEGASE 89 & 210 & 67.5\% & 57--79\% & 1,050 & 0.93\\
IEEE 118 & 186 & 86.9\% & 81--93\% & 1,050 & 0.98\\
ACTIVSg200 & 245 & 56.7\% & 49--66\% & 1,050 & 0.81\\
IEEE 300$^a$ & 411 & 36.6\% & 21--49\% & 900 & 0.93\\
PEGASE 1354 & 1,991 & 86.7\% & 81--92\% & 1,050 & 0.99\\
ACTIVSg2000$^a$ & 3,206 & 76.4\% & 61--82\% & 600 & 0.93\\
PEGASE 2869 & 4,582 & 81.0\% & 75--90\% & 1,050 & 0.98\\
\bottomrule
\multicolumn{6}{@{}p{8.3cm}@{}}{\scriptsize Nominal, Range: share of sampled pairs that are bounded, at load 1.0 and over the seven conditions. Checks: Newton solutions of bounded pairs; violations: 0 in all. Worst: largest ratio of an error of the linear prediction to its bound. $^a$Six conditions; the base with shifted dispatch has no solution.}
\end{tabular}
\end{table}

\begin{figure}[t]
\centering
\includegraphics[width=\columnwidth]{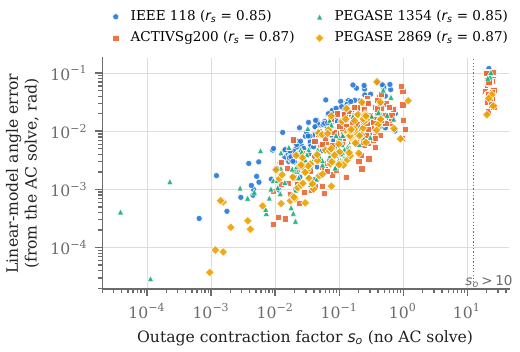}
\caption{Contraction factor of each single outage, computed without an AC solve, against the angle error of the linear model, which needs one; load 1.0, with Spearman's $r_s$. Non-contracting outages are drawn at the right.}
\label{fig:contraction}
\end{figure}

The share of pairs bounded depends on the network and falls with loading. On IEEE 39 and IEEE 57 it stays low however the box is chosen, so it reflects the networks' nonlinearity rather than a setting. A single outage is bounded only when the contraction factor of its fixed-point map is small (Fig.~\ref{fig:contraction}). The factor needs no AC solve, tracks the realized nonlinearity outage by outage (Spearman correlation 0.83--0.87), and is unchanged by any diagonal rescaling of units or per-unit bases.

\subsection{The Search Against Brute Force}

Table~\ref{tab:exact} compares the search with brute force over all non-islanding pairs. Every study returned identical violated criteria, worst values and set sizes. With breaker-to-breaker sections, IEEE 118 has 10,292 section pairs and a bounding set of 14 pairs, against 18 by branches. Thermal criteria also agree: on IEEE 118, 136 of 186 branches are violated, with a bounding set of 60 pairs by sections or 77 by branches. The node-breaker study agrees on IEEE 39, IEEE 118 and ACTIVSg200 with voltage and thermal criteria together; on ACTIVSg200, splitting a single bus leaves a part at 0.912 p.u., which only the node-breaker model shows.

\begin{table}[t]
\centering
\caption{The Search Against Brute Force (Voltage Criteria)}
\label{tab:exact}
\footnotesize
\begin{tabular}{@{}lrrr@{}}
\toprule
Study & Violated & Set size & Mismatches\\
\midrule
IEEE 118, branches & 22 / 22 & 18 / 18 & 0\\
IEEE 118, sections & 18 / 18 & 14 / 14 & 0\\
ACTIVSg200, branches & 110 / 110 & 25 / 25 & 0\\
ACTIVSg200, sections & 98 / 98 & 14 / 14 & 0\\
IEEE 118, reactive limits & 43 / 43 & 25 / 25 & 0\\
\bottomrule
\multicolumn{4}{@{}p{6.6cm}@{}}{\scriptsize Search / brute force, load 1.0. Pairs without an AC solution are reported in both and kept out of the criteria.}
\end{tabular}
\end{table}

\emph{Reactive limits.} The fixed-PV base already violates generator limits on 7 of 9 networks tested, 44--98\% of pairs from a limited base switch a further generator, and the fixed-type model's load-bus voltage error reaches 0.05--0.13 p.u. On IEEE 118 at nominal load, limits make 21 more criteria violated, all undervoltage, and the fixed-PV bounding set contains a worst pair for only 14 of the 43. The search with limits still agrees with brute force; it evaluates 66.8\% of pairs, because a pair keeps a key only when Proposition~\ref{prop:qcons} holds.

\subsection{Run Time Against Brute Force}

\begin{figure}[t]
\centering
\includegraphics[width=\columnwidth]{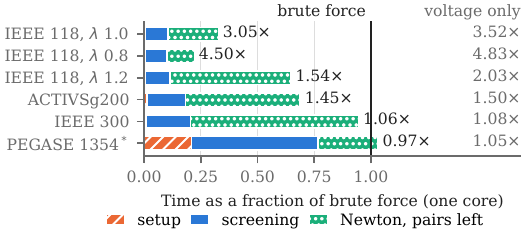}
\caption{Run time of the screened study with voltage and thermal criteria as a fraction of brute force, with the speed-up; right, the speed-up of a screen on voltages alone. $^*$PEGASE 1354: 100 sampled elements (4,946 pairs); the projection to the full network is 1.23$\times$. In every run, brute force found no violation of either criterion among the excluded pairs.}
\label{fig:wallclock}
\end{figure}

Brute force solves the AC power flow of all N-1 and N-1-1 contingencies from the base point, checking voltage and thermal criteria. The screened study runs the setup (per-element tables), tests every pair, and applies Newton to the pairs the test leaves and to every single outage. Each excluded pair is cross-checked against brute force. The six runs were executed sequentially. Fig.~\ref{fig:wallclock} gives the breakdown.

On IEEE 118, the screened study runs 3.05 times faster than brute force at load 1.0, 4.50 times at 0.8 and 1.54 times at 1.2. The screening time barely changes with loading (17 to 19\,s for 15,502 pairs); the Newton time for the remaining pairs grows as fewer are screened out (90.5\%, 81.3\% and 48.0\% of pairs). On ACTIVSg200, the speed-up is 1.45. On IEEE 300, the algorithm screens out 35.4\% of pairs at 3.5\,ms per tested pair, against 18\,ms for a Newton solve, and the speed-up is 1.06. On a 100-element subset of PEGASE 1354, the setup consumes 21\% of the brute-force time and the study runs 3\% slower (0.97); the setup grows with the number of elements and the pairs with its square, so the full network projects to 1.23.

\emph{Thermal criteria.} A screen on voltages alone excludes pairs that overload a branch: 109 of the 228 overloading pairs on IEEE 118 at load 1.0, 35 of 73 at 0.8, 485 of 1,118 at 1.2, 26 on ACTIVSg200, 24 on IEEE 300 and 4 on the PEGASE sample. Adding Proposition~\ref{prop:flow} removes all of them and lowers the share screened out by 0.2 to 3.7 percentage points, except at load 1.2 on IEEE 118, where the flow bound exceeds a rating for 16.6 points more pairs, 485 of which do overload a branch. The flow bound adds 6 to 12\% to the screening time.

\emph{Fast and tight settings.} Across separate runs of the voltage screen on IEEE 39, IEEE 118, ACTIVSg200, and a PEGASE 1354 sample, the tight setting increased the share of pairs screened out by 0.1 to 1.5 percentage points and was never faster overall; for PEGASE 1354, it costs 138\,ms per pair against 14\,ms, since the whole pair matrix has $1.2\times10^7$ entries.
\subsection{The Chord Test}

The chord test of Section~\ref{sec:tiers} was run on all 15,502 pairs of IEEE 118 and on samples of 3,000, 300 and 40 pairs of ACTIVSg200, PEGASE 1354 and PEGASE 2869. It succeeded for every pair with an AC solution and failed for every pair without one. Tiers 1 and 2 need only the base factorization and account for 98.7\%, 99.97\%, 94.9\% and 77.5\% of the successes; tier 4, the only tier that factors a pair, was needed for 10 pairs in all. The radii sit at the predicted floor, about $10^{-10}$~p.u.\ on the small systems and $2\times10^{-8}$ on PEGASE, where admittances reach $3.5\times10^4$~p.u.

\subsection{Redispatch}

The procedure of Section~\ref{sec:acadj} was executed on every first contingency of IEEE 118 and ACTIVSg200 at load 1.0, with a 10\% ramp and a budget of 900~s per first contingency; first contingencies left without a bound, or with a witness not yet confirmed irreducible, were rerun with budgets of up to 4~h. Table~\ref{tab:acadj} gives the outcomes and compares them with the DC program of \cite{thackerLX} on identical ratings.

\begin{table}[t]
\centering
\caption{AC N-1-1 With Redispatch, and the DC Outcome of the Same First Contingencies}
\label{tab:acadj}
\footnotesize
\setlength{\tabcolsep}{4pt}
\begin{tabular}{@{}lrrrrrr@{}}
\toprule
& \multicolumn{3}{c}{IEEE 118} & \multicolumn{3}{c}{ACTIVSg200}\\
\cmidrule(lr){2-4}\cmidrule(l){5-7}
AC outcome & Count & DC I & DC S & Count & DC I & DC S\\
\midrule
Secure, $u=0$ & 29 & 0 & 29 & 21 & 0 & 21\\
Secure, redispatch & 62 & 0 & 62 & 11 & 0 & 11\\
Insecure & 67 & 39 & 28 & 109 & 98 & 11\\
Undecided & 19 & 11 & 8 & 32 & 23 & 9\\
\bottomrule
\multicolumn{7}{@{}p{8.3cm}@{}}{\scriptsize Undecided: no control found that meets every limit, and no relaxation that rules one out (Section~\ref{sec:acadj}). DC I / DC S: first contingencies the DC program calls insecure / secure (with or without redispatch). Witness pairs: 67 and 114 for the insecure, 113 and 14 (irreducible) for the secure.}
\end{tabular}
\end{table}

\emph{Secure outcomes.} pandapower, a distinct solver and formulation, re-solved every post-$k$ and post-$(k,j)$ state of the secure first contingencies at the stored adjustment: 16,016 AC solves on IEEE 118 and 5,482 on ACTIVSg200; all converged, with the worst criterion never above its bound.

\emph{Witnesses.} Every insecure first contingency of IEEE 118 has a one-scenario witness, against the Helly bound of 54. On ACTIVSg200, 107 have one scenario, one has two and one has five, against 38. For those secured with redispatch, the deletion filter reduced 875 collected partners to 113 on IEEE 118 and 25 to 14 on ACTIVSg200. The bounding sets with redispatch have 180 and 128 pairs, out of about 31,000 and 29,800 ordered pairs.

\emph{Undecided outcomes.} The undecided group is 19 of 177 first contingencies on IEEE 118 and 32 of 173 on ACTIVSg200. At the best control found, 14 of the 19 and 24 of the 32 are 3\% or more over a limit, with pandapower replicating all violations within $8\times10^{-10}$. The relaxation remains feasible in all such instances (on three ACTIVSg200 cases in every completed round), so it cannot prove that no control exists. The closest cases were searched from 19 starts each; every start ended at the same smallest violation, so insecurity is probable but not guaranteed. For $k=2$ on IEEE 118, the exact chordal SDP relaxation with current cuts yields an optimal violation of order $10^{-9}$, while all searches end 35\% above a rating, so no valid inequality of that relaxation can show it insecure.

\emph{AC against DC.} The DC program labels 28 of the 67 insecure first contingencies of IEEE 118 as secure, and 11 of the 109 on ACTIVSg200, and never mislabels a secure one as insecure. The linear model is thus not a safe screen for AC N-1-1 with adjustment, and on the decided first contingencies all of its errors fall on the unsafe side.

\section{Discussion}\label{sec:discussion}

\emph{What is guaranteed.} The error bound, and with it the upper bound on each branch's loading, is guaranteed for this model and was never exceeded. The agreement of the search with brute force follows from it. The proportion of bounded pairs varies with the network and the loading.

\emph{Computing cost.} The speed-up follows the share of pairs screened out. A pair costs about five applications of the test's operator plus fixed per-pair work, against one sparse Newton solve. At PEGASE's size the dense product, which grows like $n^2$, is about a tenth of a pair's cost; the rest grows like $n$ with large constants. A test that scales to larger networks has to make this work grow with the outage's neighborhood rather than with the network.

\emph{Uniform criteria.} The studies apply identical violation criteria to every element: one rule defines all voltage bands and one factor sets every rating. In practice the criteria vary. Voltage limits depend on owner and voltage class, some buses limit the voltage change after a contingency, branches have seasonal and emergency ratings, and some elements are monitored but not enforced. The bound of Section~\ref{sec:test} is independent of these limits, so distinct limits per element only alter which intervals fall within them. They do change the findings here: the share of pairs screened out, the violated criteria, the bounding sets, and the redispatch results. Studies with the criteria of an actual planning area are the next step.

\emph{Limitations.} The AC model is the positive-sequence bus--branch formulation with fixed taps and shunts. Reactive limits appear in the search and the consistency check, but the reactive-limit search uses an earlier version of the pair test. The node-breaker layouts are synthetic. As in the linear setting, pairs that island a bus are excluded from the screen. The bounds are for the post-contingency equilibrium, not dynamics. With redispatch, 19 of 177 first contingencies on IEEE 118 and 32 of 173 on ACTIVSg200 remain undecided, and the relaxation separates them only under very tight state bounds. A decision can be costly (three on ACTIVSg200 needed 2~h), controls are real power only, and emergency ratings and a second corrective action, which the DC program of \cite{thackerLX} includes, are not yet in the AC procedure.

\section{Conclusion}\label{sec:conclusion}

The error of the linear prediction of an N-1-1 contingency in AC can be bounded with a guarantee, floating-point arithmetic included. On the networks of up to 300 buses that were timed, screening voltage and thermal criteria against this bound is faster than evaluating every contingency. In polar edge coordinates, the outage algebra of the linear models carries over, and one check per pair, assembled from per-element tables, shows that the AC solution lies in a box around the prediction. Since this box bounds all voltages and branch loadings, a single test screens both criteria. The same intervals drive a search for the worst pairs that agreed with brute force in every study, with reactive limits, sections and node-breaker events, and a chord test handles pairs far from the base. With redispatch between the outages, most first contingencies are shown to be secure or insecure, though the DC model labels some of the insecure ones as secure. The accuracy of the bound and its cost are distinct, and a rule retains a speed technique only when it saves more screening time than the Newton time of the pairs it no longer screens out. Two challenges remain: larger networks require a test whose work per pair scales with the outage's neighborhood rather than the entire network, and studies need limits that vary between elements.

\bibliographystyle{IEEEtran}
\bibliography{references}

\end{document}